\documentclass[twocolumn]{aastex631}

\usepackage{amsmath}
\usepackage{xcolor}
\usepackage{bm}

\newcommand{\sn}{SN\,2026sqf}
\newcommand{\lat}{\textit{Fermi}-LAT}
\newcommand{\TS}{\mathrm{TS}}
\newcommand{\GeV}{\,\mathrm{GeV}}
\newcommand{\MeV}{\,\mathrm{MeV}}
\newcommand{\ergs}{\,\mathrm{erg\,s^{-1}}}
\newcommand{\fluxu}{\,\mathrm{ph\,cm^{-2}\,s^{-1}}}
\newcommand{\efluxu}{\,\mathrm{erg\,cm^{-2}\,s^{-1}}}
\newcommand{\msunyr}{\,M_\odot\,\mathrm{yr^{-1}}}
\newcommand{\kms}{\,\mathrm{km\,s^{-1}}}
\newcommand{\TSu}{\TS_\mathrm{unbinned}}   

\definecolor{linkcolor}{HTML}{3769AD}
\definecolor{sedburgundy}{HTML}{9E2A3B}
\definecolor{sedteal}{HTML}{28666E}
\definecolor{sedgray}{HTML}{7C8793}

\hypersetup{
    colorlinks=true,
    linkcolor=linkcolor,
    citecolor=linkcolor,
    urlcolor=linkcolor
}

\shorttitle{GeV $\gamma$-rays coincident with SN\,2026sqf}
\shortauthors{Crnogor\v{c}evi\'{c} et al.}

\begin{document}

\title{Evidence for the First GeV $\bm{\gamma}$-ray Signal from a Thermonuclear Supernova}

\author[0000-0002-7604-1779]{Milena Crnogor\v{c}evi\'{c}}
\affiliation{GRAPPA, Institute of Physics, University of Amsterdam, Science Park 904, 1098 XH Amsterdam, The Netherlands}
\email{m.crnogorcevic@uva.nl}

\author[0000-0002-4163-4996]{Ariel Goobar}
\affiliation{The Oskar Klein Centre, Department of Physics, Stockholm University, AlbaNova, SE-106 91 Stockholm, Sweden}
\email{ariel@fysik.su.se}

\author[0000-0001-9888-0971]{Tim Linden}
\affiliation{The Oskar Klein Centre, Department of Physics, Stockholm University, AlbaNova, SE-106 91 Stockholm, Sweden}
\email{linden@fysik.su.se}

\begin{abstract}
Type Ia supernovae that interact with dense circumstellar material (SNe Ia-CSM) can drive fast shocks into dense gas. Such collisions could efficiently produce $\gamma$-rays. However, GeV emission has not yet been observed from a thermonuclear supernova. Using 154 days of \lat\ data, we search for $\gamma$-rays from \sn, the closest observed SN Ia-CSM (19\,Mpc), in the starburst galaxy NGC\,3310. We find a hard $\gamma$-ray excess at the supernova position that appears only after its discovery, with a local significance of $3.8\sigma$ above 1\,GeV.  Optimizing the time window and energy threshold, and correcting for the resulting trials factor, yields an estimated post-trial significance of $\approx3.7\sigma$. The photon arrival times within these 154 days are consistent with a constant source, but 17.9 years of pre-discovery data at the same position limit any constant emission above 5\,GeV to less than 4\% of the post-discovery flux. The same search applied to 42 non-overlapping pre-discovery intervals of equal length reaches at most half the observed test statistic obtained for \sn. Assuming a hadronic origin for the excess, the $\gamma$-ray luminosity requires $\gtrsim5\%$ of the shock power to go into protons. A leptonic origin would need a similar fraction in electrons ($\gtrsim2\%$), at the upper end of the efficiencies found in kinetic simulations of strong shocks. If confirmed, this would be the first GeV $\gamma$-ray signal from a thermonuclear supernova.
\end{abstract}


\section{Introduction} \label{sec:intro}

Supernova ejecta that run into dense circumstellar material (CSM) can drive shocks that accelerate protons to high energies \citep{murase2011,murase2019}.  At the densities inferred for interacting supernovae, these protons lose most of their energy to inelastic proton--proton ($pp$) collisions before they escape \citep{murase2019}. The $\gamma$-ray luminosity from the resulting $\pi^0$ decays is set by the kinetic power dissipated at the shock and the fraction $\epsilon_p$ of that power that goes into protons. Electrons accelerated at the shock can also produce $\gamma$-rays via the inverse-Compton scattering of optical photons from the supernova, although the corresponding efficiency, $\epsilon_e$, is expected to be much smaller than for protons \citep{park2015}. Searches with the \textit{Fermi} Large Area Telescope \citep[LAT;][]{atwood2009} have found no significant emission from interacting core-collapse supernovae \citep{ackermann2015}, including the nearby SN\,2023ixf \citep{Marti-Devesa:2024hic}, and only tentative associations with a few other supernovae \citep{yuan2018,xi2020}. Superluminous supernovae are also mostly undetected \citep{RT_2018A&A...611A..45R,crnogorcevic2026},
with the exception of SN\,2017egm, detected at $>5\sigma$ by \citet{Acero:2026slsn} and attributed to a central engine \citep{Li:2024ics,crnogorcevic2026,Acero:2026slsn}. Classical novae, on the other hand, are established shock-powered GeV sources \citep{ackermann2014,Cheung:2022joh}.

SNe Ia-CSM are thermonuclear explosions whose spectra show strong, intermediate-width hydrogen lines from interaction with dense, hydrogen-rich CSM \citep{hamuy2003,dilday2012,silverman2013}. They are rare, making up 0.02--0.2\% of SNe Ia \citep{sharma2023}. Until recently, SN\,2020eyj was the only SN Ia detected in the radio \citep{kool2023}, and a late-time VLA survey of 29 SNe Ia-CSM yielded no detections of confirmed members of the class \citep{griffith2025}. No SN Ia has thus far been detected in GeV $\gamma$-rays. The only $\gamma$-ray emission detected from a thermonuclear supernova is that associated with the radioactive decay of $^{56}$Ni and $^{56}$Co in SN\,2014J at MeV energies \citep{churazov2014,diehl2014}. 

On July 8, 2026, the supernova \sn\ was observed in the nearby starburst galaxy NGC\,3310. At a distance of  $19.0\pm1.5$\,Mpc, it is the closest known SN Ia-CSM, about four times closer than the previous closest object in the class, SN\,2012ca at $\sim80$\,Mpc \citep{szalai2026}. Moreover, its recent detection at radio wavelengths \citep{baerway2026} makes it only the second SN Ia-CSM detected in the radio. Its proximity and evidence for non-thermal emission make \sn\ a particularly promising target for a search for GeV $\gamma$-rays from a thermonuclear supernova.

In this \textit{Letter}, we report evidence for GeV $\gamma$-ray emission coincident with \sn. An analysis of the first 154 days of LAT data following its discovery yields a hard $\gamma$-ray excess with a local significance of $3.8\sigma$ above 1\,GeV (Section~\ref{sec:lat_apriori}). Scanning over time windows and energy thresholds, we obtain an estimated post-trial significance of $\approx3.7\sigma$ (Section~\ref{sec:scan}). We find no comparable excess at the same position in 17.9 years of pre-discovery LAT data, disfavoring steady emission from the host galaxy as the origin of the excess (Sections~\ref{sec:host} and~\ref{sec:disc}). We discuss possible origins of the excess and its implications for particle acceleration in thermonuclear supernovae (Section~\ref{sec:disc}).

\begin{figure*}
\centering
\includegraphics[width=0.9\textwidth]{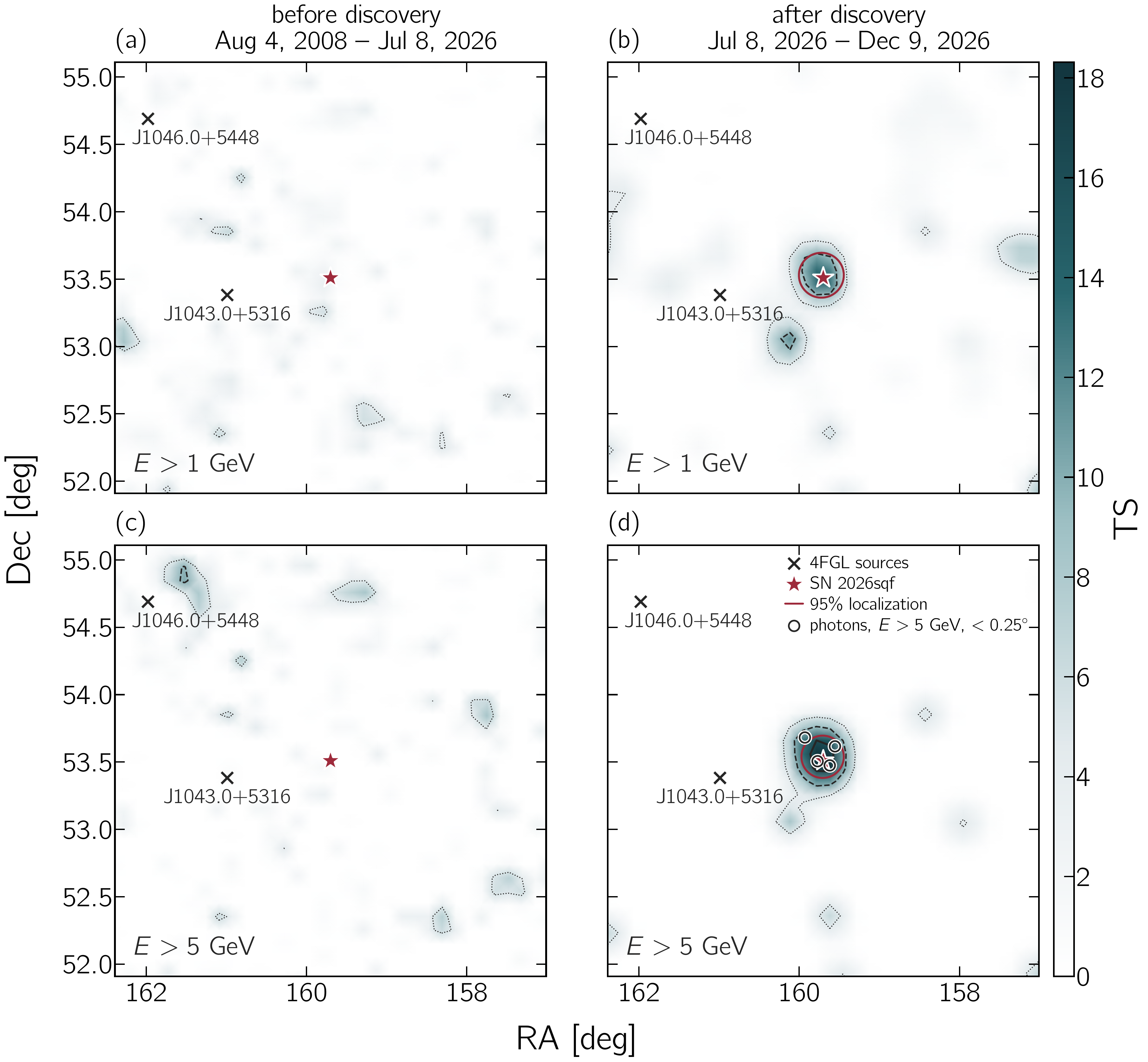}
\caption{TS maps around \sn\ before (left; August 4, 2008 -- July 8, 2026) and after (right; July 8, 2026 -- December 9, 2026) the discovery, above 1\,GeV (top) and 5\,GeV (bottom). The star marks \sn, the burgundy circle the 95\% localization region, and the crosses 4FGL\,J1043.0+5316 and J1046.0+5448 at their positions refit to the pre-discovery data. The open circles mark the four photons above 5\,GeV within $0.25^\circ$ of \sn\ (Table~\ref{tab:photons}).}
\label{fig:tsmap}
\end{figure*}

\section{\sn} 
\label{sec:sn}

\sn\ is at R.A.\,$=10^\mathrm{h}38^\mathrm{m}47\fs949$, Dec.\,$=+53^\circ30'34\farcs06$ (J2000), about $29''$ (2.7\,kpc) from the nucleus of the starburst galaxy NGC\,3310 ($z=0.003312$). It was discovered on July 8, 2026 (MJD 61229.25) at an unfiltered magnitude of 12.9 \citep{wiggins2026}. The Zwicky Transient Facility (ZTF) detected the supernova approximately two hours earlier, at $m_r=13.88\pm0.03$ \citep{rehemtulla2026}. The last pre-discovery non-detections were on MJD 61226.23 ($m_\mathrm{clear}>19$; \citealt{rehemtulla2026}) and MJD 61227.89, ($>18.6$\,mag)\footnote{\href{https://www.wis-tns.org/object/2026sqf}{\texttt{https://www.wis-tns.org/object/2026sqf}}, accessed on December 10, 2026.} thus constraining the onset of detectable optical emission within 1.4 days of discovery. We use the discovery epoch as our reference time $t_0$ and adopt the distance $D=19.0\pm1.5$\,Mpc of \citet{szalai2026}.

In pre-discovery JWST observations from March 2026, \citet{szalai2026} identified a dusty source at the position of \sn\ resembling an asymptotic giant branch star. Early spectra of \sn\ showed narrow H and He emission lines, and it was initially classified as a Type II supernova (\citealt{szalai2026}, and references therein). Its subsequent photometric and spectral evolution led to its reclassification as an SN Ia-CSM \citep{midavaine2026,rehemtulla2026}. Spectra obtained over the first three weeks show features characteristic of overluminous SNe Ia (\ion{Fe}{3}, \ion{Si}{2}, \ion{Ca}{2}, and weak \ion{S}{2} lines), in addition to strong hydrogen emission, and are best described by SN Ia-CSM templates \citep{szalai2026}. Subsequent near-infrared observations showed that \sn\ was considerably brighter than normal SNe Ia, with a luminosity comparable to that of strongly interacting SNe Ia-CSM \citep{uno2026}.

Shortly after its discovery, \sn\ was also the target of searches for high-energy neutrinos and very-high-energy $\gamma$-rays. IceCube found no neutrinos associated with \sn\ in a time window spanning five days prior to and one day after discovery \citep{icecube2026atel}. Similarly, MAGIC reported no significant emission above 800\,GeV on day 10 \citep{paneque2026}.

On December 5, 2026---about 150 days after discovery---\sn\ was detected in radio with the Very Large Array (VLA), with a flux density of $0.019\pm0.008$\,mJy at 15.2\,GHz and a tentative detection at 9.67\,GHz ($\sim0.04$\,mJy) \citep{baerway2026}. At the distance of \sn, the measured flux at 15.2\,GHz corresponds to a spectral luminosity of $L_\nu(15.2\,\mathrm{GHz})\approx8\times10^{24}\,\mathrm{erg\,s^{-1}\,Hz^{-1}}$. Earlier VLA observations on day 10 yielded upper limits of $\sim0.1$\,mJy in the Ku band and $\sim0.3$\,mJy in the X band. Both of the earlier upper limits are above the fluxes measured on December 5, so the radio evolution between the two epochs remains unconstrained.

The host galaxy of \sn, NGC\,3310, is a starburst galaxy with an infrared luminosity $L_\mathrm{IR}\approx4\times10^{10}\,L_\odot$ \citep{sanders2003} and a star-formation rate of $\approx6\msunyr$ \citep{lehmer2015}. Since the $\gamma$-ray luminosities of star-forming galaxies are known to scale with their star-formation rates \citep{ackermann2012,ajello2020}, NGC\,3310 itself is a potential source of GeV $\gamma$-ray emission. Using the correlations between the $\gamma$-ray and infrared luminosities of star-forming galaxies \citep{ackermann2012,Linden:2016fdd}, we expect an energy flux of $\sim1.3\times10^{-13}\efluxu$ above 1\,GeV, well below the typical point-source sensitivity of the LAT. The angular resolution of the LAT at 10\,GeV ($\sim0.1^\circ$) is more than an order of magnitude larger than the angular separation between \sn\ and the nucleus of NGC\,3310 ($29''$), preventing us from distinguishing between the two spatially.

\section{\textit{Fermi}-LAT analysis} 
\label{sec:lat}

\subsection{Data and likelihood analysis} 
\label{sec:lat_data}

We select P8R3 \texttt{SOURCE}-class events \citep{bruel2018} (\texttt{evclass}=128, \texttt{evtype}=3) within $20^\circ$ of \sn, taken between July 8 and December 9, 2026. We apply a zenith-angle cut of $100^\circ$ and the standard good-time-interval filters. We perform a binned likelihood analysis using \texttt{fermipy} v1.4.0 \citep{wood2017}, the Fermitools v2.2.0 \citep{fermitools2019}, and the \texttt{P8R3\_SOURCE\_V3} instrument response functions. We adopt a $10^\circ\times10^\circ$ region of interest (RoI) with $0.1^\circ$ pixels and 8 logarithmic energy bins per decade from the chosen energy threshold up to 500\,GeV. The model contains all 4FGL-DR4 sources \citep{abdollahi2020,ballet2023} within $15^\circ$, the Galactic diffuse model \texttt{gll\_iem\_v07}, and the isotropic template \texttt{iso\_P8R3\_SOURCE\_V3\_v1}. We model \sn\ as a point source with a power-law spectrum, and fix the photon index to $\Gamma=2$. The normalizations of nearby sources and of the diffuse components are free, and energy dispersion is included for all components except the diffuse templates and the target. Two cataloged sources lie within $1.8^\circ$---4FGL\,J1043.0+5316, located $0.67^\circ$ away and strongly variable (variability index 195), and 4FGL\,J1046.0+5448. We define the test statistic, $\TS=2\Delta\ln\mathcal{L}$. For a source with only the normalization free, the local significance is $\approx\sqrt{\TS}$ \citep{wilks1938}. We note that, in the low-count $\gamma$-ray regime, the distribution of the TS under the null hypothesis does not necessarily follow a $\chi^2$ distribution, thus requiring us to calibrate the significance of an observation using resampling of the LAT data. 

\subsection{Full window from discovery} 
\label{sec:lat_apriori}

Over the full time window from $t_0$ to December 9, we find an excess at the position of \sn\ with $\TS=14.0$ above 500\,MeV (Table~\ref{tab:fits}). Increasing the minimum energy to 1\,GeV, where the LAT point-spread function (PSF) is narrower, gives $\TS=14.4$ ($3.8\sigma$ local) and an energy flux $F(1$--$500\GeV)=(3.9\pm1.8)\times10^{-12}\efluxu$. The excess is concentrated in the three spectral bins between 5.5 and 12.7\,GeV ($\TS=5.9$, 9.1, and 8.1; Appendix~\ref{app:sed}, Figure~\ref{fig:sed}). Allowing the photon index to vary, we obtain $\Gamma=1.8\pm0.4$ above 1\,GeV, with $\Delta\TS=0.3$, consistent with the fixed $\Gamma=2$. Our results are insensitive to the event class, the zenith-angle cut, and the treatment of the PSF event types: in all cases the TS changes by less than 1 and the fluxes by less than 10\% (Appendix~\ref{app:robust}).


Four \texttt{SOURCE}-class photons above 5\,GeV arrived within $0.25^\circ$ of \sn\ after $t_0$, between days 27 and 114 (Table~\ref{tab:photons} in Appendix~\ref{app:photons}; Figure~\ref{fig:tsmap}d). Three of them arrived within $0.15^\circ$, and all four pass the more restrictive \texttt{CLEAN} and \texttt{ULTRACLEAN} event selections. From the photon counts in a $1$--$2^\circ$ annulus around \sn, with the 4FGL sources masked, we estimate that only 0.02 and 0.07 background photons above 5\,GeV are expected within $0.15^\circ$ and $0.25^\circ$ of \sn, respectively, over the 154 days (Table~\ref{tab:archive}).

Allowing the position of the source to vary in our likelihood analysis, we localize the excess to $0.02^\circ$ and $0.03^\circ$ from \sn\ above 1 and 5\,GeV, respectively, with corresponding 95\% localization radii of $0.17^\circ$ and $0.16^\circ$. While both localization regions encompass the nucleus of NGC\,3310, they exclude the nearby variable source 4FGL\,J1043.0+5316, located $0.67^\circ$ from \sn.

In Figure~\ref{fig:tsmap}, we show TS maps of the region around \sn, with \sn\ removed from the model, for the pre-discovery data (August 4, 2008 -- July 8, 2026) and for the first 154 days after discovery. Because the 4FGL-DR4 catalog is based on the first 14 years of LAT data \citep{ballet2023}, and because the nearby source 4FGL\,J1043.0+5316 is variable, we refit the positions of 4FGL\,J1043.0+5316 and 4FGL\,J1046.0+5448 using the full pre-discovery data set, leaving the spectra of all sources within $3^\circ$ free. The best-fit positions of the two sources shift by $0.18^\circ$ and $0.29^\circ$ relative to their catalog positions, increasing their angular separations from \sn\ from $0.67^\circ$ to $0.78^\circ$ and from $1.68^\circ$ to $1.78^\circ$, respectively. Adopting these positions in our post-discovery analysis changes the TS of \sn\ by less than 1 at all three energy thresholds. In the pre-discovery data, we find no significant excess at the position of \sn\ ($\TS=1.7$ and 0.3 above 1 and 5\,GeV, respectively), and no additional point source with $\TS>16$ within $3^\circ$ of \sn. In the post-discovery data, the excess coincident with \sn\ is the most significant feature within $1.5^\circ$ above 5\,GeV (peak $\TS=18.3$; the next strongest has $\TS=8.3$).

\begin{deluxetable*}{lccccccc}
\tablecaption{\lat\ likelihood fits at the position of \sn\ ($\Gamma=2$ fixed). \label{tab:fits}}
\tablehead{
\colhead{Interval} & \colhead{Days since $t_0$} & \colhead{$E_\mathrm{min}$} & \colhead{TS} & \colhead{Local $\sigma$} & \colhead{$N_\mathrm{pred}$} & \colhead{Photon flux} & \colhead{Energy flux} \\
\colhead{} & \colhead{} & \colhead{(GeV)} & \colhead{} & \colhead{} & \colhead{} & \colhead{($10^{-10}\fluxu$)} & \colhead{($10^{-12}\efluxu$)}
}
\startdata
\multicolumn{8}{l}{\textit{Full window}} \\
2026 Jul 08 -- Dec 09 & $0$ -- $154$ & 0.5 & 14.0 & 3.7 & 14.3 & $6.8\pm3.2$ & $3.8\pm1.8$ \\
2026 Jul 08 -- Dec 09 & $0$ -- $154$ & 1 & 14.4 & 3.8 & 8.9 & $3.9\pm1.8$ & $3.9\pm1.8$ \\
\multicolumn{8}{l}{\textit{Refined, selected from the data (Section~\ref{sec:scan}; local values, see text for post-trial)}} \\
2026 Jul 08 -- Dec 09 & $0$ -- $154$ & 5 & 20.1 & 4.5 & 4.3 & $1.8\pm1.0$ & $6.8\pm3.6$ \\
2026 Aug 02 -- Oct 31 & $25$ -- $115$ & 5 & 21.8 & 4.7 & 4.1 & $3.0\pm1.6$ & $11.1\pm5.8$ \\
\multicolumn{8}{l}{\textit{Pre-discovery (Section~\ref{sec:host})}} \\
2008 Aug 04 -- 2026 Jul 08 & $-6547$ -- $0$ & 1 & 1.7 & \nodata & 12.9 & $<0.37$ & $<0.37$ \\
2008 Aug 04 -- 2026 Jul 08 & $-6547$ -- $0$ & 5 & 0.3 & \nodata & 1.0 & $<0.063$ & $<0.24$ \\
\enddata
\tablecomments{Photon and energy fluxes are integrated from $E_\mathrm{min}$ to 500\,GeV. Errors are $1\sigma$ statistical. The local significance is $\sqrt{\TS}$ for one degree of freedom. Pre-discovery values are 95\% upper limits ($\TS<4$); the best-fit pre-discovery photon fluxes are $(1.4\pm1.2)\times10^{-11}$ and $(1.0\pm2.3)\times10^{-12}\fluxu$ above 1 and 5\,GeV.}
\end{deluxetable*}

\subsection{Refined time window and energy threshold}
\label{sec:scan}

Motivated by the spectral and temporal properties of the excess (Appendices~\ref{app:sed} and \ref{app:photons}), we investigate whether restricting the time window and increasing the minimum photon energy improves its significance. To account for the trials associated with these choices, we perform a systematic scan over all time windows between $t_0$ and December 9, 2026 in increments of 5 days, adopting four minimum energy thresholds, $E_\mathrm{min}\in\{0.5,1,2,5\}\GeV$, for a total of 1984 hypotheses.

To estimate the post-trial significance of the excess, we repeat our scan on a large number of null realizations (see below and Section~\ref{sec:host}). As this amounts to approximately $6\times10^6$ likelihood fits, we adopt a computationally less expensive approach based on an unbinned likelihood analysis. In particular, we assume an $E^{-2}$ source spectrum and use \texttt{gtpsf} to account for the different PSFs of front- and back-converting events. We estimate the background spectrum by fitting a power law to the data within a $2$--$6^\circ$ annulus around \sn, masking the 4FGL sources, and compute the exposure as a function of time using the spacecraft data and the LAT effective area. As in our full likelihood analysis, we allow the normalizations of the nearby 4FGL sources to vary. We denote the TS obtained with this approach as $\TSu$ and find that, for a given time window and energy threshold, $\TSu$ is 1.0--1.4 times the TS obtained with \texttt{fermipy}. We use $\TSu$ throughout the scan and in the corresponding null realizations, while we use the full \texttt{fermipy} analysis to obtain the fluxes and local significances reported in Table~\ref{tab:fits}.

We find the largest excess for a time window spanning days 25--115 (August 2 -- October 31, 2026) and a minimum energy of 5\,GeV, with $\TSu=25.6$. The TS is relatively insensitive to small variations in the choice of the time window, with neighboring windows yielding $\TSu\approx24$--25. Performing the full \texttt{fermipy} likelihood analysis for this choice of time window and energy threshold, we obtain $\TS=21.8$, corresponding to a local significance of $4.7\sigma$ (Table~\ref{tab:fits}).

Given the small number of photons contributing to the excess, the TS distribution need not follow its asymptotic form. Furthermore, the time windows and energy thresholds considered in our scan are highly correlated. We therefore estimate the post-trial significance empirically by repeating the scan at 54 blank-sky positions and on time-scrambled realizations of the data at each position, for a total of 1674 null realizations (Appendix~\ref{app:trials}).

\begin{figure*}
\centering
\includegraphics[width=0.8\textwidth]{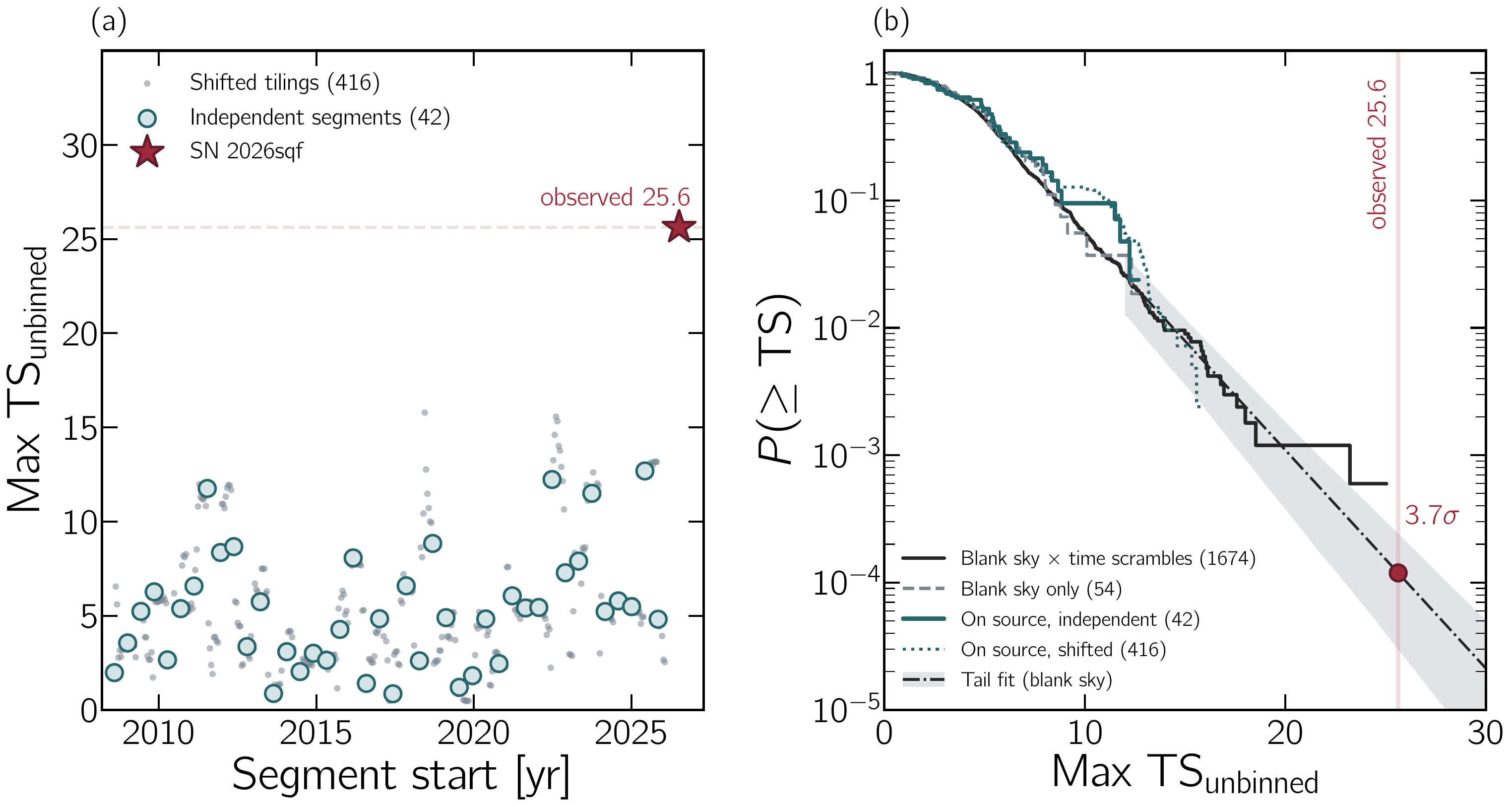}
\caption{Statistical calibration of the excess at \sn. The faint lines, and the star in (a), mark the value at \sn, $\TSu=25.6$.
(a) Pre-discovery intervals: maximum $\TSu$ in each 154-day pre-discovery interval at the position of \sn, against the start of the interval, for the 42 non-overlapping intervals (circles) and the 416 overlapping intervals of ten shifted tilings (dots). (b) Complementary cumulative distribution functions, $P(\geq\TSu)$, of the maximum $\TSu$ obtained from the 1674 blank-sky null realizations (black), the original data at the 54 blank-sky positions (gray dashed), and the 42 non-overlapping (petrol) and 416 overlapping (petrol dotted) pre-discovery intervals at the position of \sn. The dash-dotted curve shows an exponential fit to the tail of the distribution of all 1674 realizations above $\TSu=12$. The shaded band indicates the 16th--84th percentiles of the fitted distributions obtained by resampling the 54 blank-sky positions with replacement, including their corresponding time-scrambled realizations. Extrapolating the fit to the observed $\TSu=25.6$ (circle), we obtain $p\approx1.2\times10^{-4}$, corresponding to an estimated post-trial significance of $3.7\sigma$. 
}
\label{fig:stats}
\end{figure*}

In Figure~\ref{fig:stats}b, we show the distributions of maximum $\TSu$ values obtained from these realizations. In the original data at the 54 blank-sky positions, we find a maximum $\TSu$ of 12.7. None of the 1674 null realizations, including those obtained by time scrambling, reaches the value obtained at the position of \sn\ ($\TSu=25.6$).

Considering the limited statistics of our null sample, we fit the tail of the distribution of maximum $\TSu$ values with an exponential function. Extrapolating the fitted distribution to the observed $\TSu$, we obtain $p\approx1.2\times10^{-4}$, corresponding to an estimated post-trial significance of $3.7\sigma$. To estimate the uncertainty in this extrapolation, we bootstrap the blank-sky positions, obtaining a median significance of $3.7\sigma$, with the 16th and 84th percentiles at 3.5 and 4.0$\sigma$, respectively. The details of the calibration and the scope of the trials accounted for in this estimate are discussed in Appendix~\ref{app:trials}.

We also investigate whether the arrival times of the photons at the position of \sn\ are consistent with those expected from a constant source over the first 154 days after discovery. In 62\% of the 1000 time-scrambled realizations at the position of \sn, we obtain a maximum $\TSu$ equal to or larger than that observed in our data (Appendix~\ref{app:trials}; Figure~\ref{fig:trials}c). We thus find no evidence for temporal variability or clustering beyond that expected from a constant source. In the following section, we use the pre-discovery LAT data to investigate whether the excess could in fact originate from such a persistent source.

\subsection{Pre-discovery LAT observations}
\label{sec:host}

To investigate whether the excess at the position of \sn\ could originate from a persistent $\gamma$-ray source, we analyze the 17.9 years of LAT data preceding the \sn\ discovery.

\textit{Constant emission.} --- In Table~\ref{tab:archive}, we compare the number of photons observed in the vicinity of \sn\ before and after its discovery for different energy and angular cuts. In particular, above 5\,GeV and within $0.15^\circ$ of \sn, we find three photons in the post-discovery data, with an expected background contribution of only 0.02 photons. Assuming a constant source emitting at the post-discovery rate, we would expect approximately 119 excess photons in the pre-discovery data, whereas we find an excess of only $0.7\pm1.5$ photons. Performing the full likelihood analysis of the pre-discovery data, we find no significant excess at the position of \sn\ ($\TS=1.7$ and 0.3 above 1 and 5\,GeV, respectively). In fact, the photon fluxes obtained in our post-discovery analysis exceed the corresponding 95\% confidence-level upper limits from the pre-discovery analysis by factors of 11 and 29 above 1 and 5\,GeV, respectively. We can thus exclude the possibility of a constant source emitting at the flux observed following the discovery of \sn. We additionally note that there is no source at this position in the 4FGL-DR4 catalog, which is based on 14 years of LAT observations. These results also disfavor star formation within NGC\,3310 as the origin of the excess, since the $\gamma$-ray emission from star formation is expected to be constant over the timescales probed by the LAT.

\textit{On-source trials.} --- The pre-discovery data also allow us to estimate the probability of finding a comparable excess at the position of \sn\ itself. Unlike the blank-sky trials, this approach incorporates any contribution from the host galaxy, nearby 4FGL sources, and the local diffuse background into the null distribution.

In Figure~\ref{fig:stats}a, we show the maximum $\TSu$ obtained by repeating our scan over 42 non-overlapping intervals of 154 days preceding the discovery of \sn. None of these intervals yields an excess comparable to that observed in our post-discovery analysis ($\TSu=25.6$), with the largest $\TSu$ being 12.7. We obtain similar results when varying the boundaries of the pre-discovery intervals, with a maximum $\TSu$ of 15.8 across 416 overlapping intervals.

In Figure~\ref{fig:stats}b, we compare the distributions of maximum $\TSu$ values obtained from the pre-discovery data at the position of \sn\ and from the blank-sky trials. We find no statistically significant difference between the two distributions over the range probed by the pre-discovery sample. Following the same approach as for the blank-sky trials, we fit the tail of the distribution obtained from the 42 non-overlapping intervals. We obtain an estimated post-trial significance of 3.3--3.6$\sigma$, consistent with that obtained from the blank-sky trials. The details of these tests are presented in Appendix~\ref{app:trials}.

\section{Discussion}
\label{sec:disc}

\subsection{Alternative Origins of the Excess}
\label{sec:origin}

The excess at the position of \sn\ has an estimated significance of $\approx3.7\sigma$ after accounting for the trials associated with our scan over time windows and energy thresholds (Section~\ref{sec:scan}). Over the full time window from discovery, we find a local significance of $3.8\sigma$ above 1\,GeV (Section~\ref{sec:lat_apriori}). While a statistical fluctuation remains possible, we consider several astrophysical alternatives to an origin in \sn~below.

\vspace{0.1cm}

\textit{NGC\,3310.} --- The $\gamma$-ray flux expected from star formation in NGC\,3310 is a factor of $\approx30$ below that measured following the discovery of \sn\ (Appendix~\ref{app:sed}). Furthermore, the 17.9 years of pre-discovery LAT observations constrain any constant emission at this position to less than $4\%$ of the post-discovery flux above 5\,GeV (Section~\ref{sec:host}). We can thus exclude steady emission from the host galaxy as the origin of the excess. While X-ray observations of NGC\,3310 find no strong evidence for an active galactic nucleus (AGN) \citep{jenkins2004}, the detection of nuclear Fe\,K$\alpha$ emission suggests the possible presence of a hidden AGN \citep{tzanavaris2007}. Subsequent observations with \textit{Chandra} and \textit{NuSTAR} are consistent with either a low-luminosity AGN or emission from X-ray binaries \citep{lehmer2015}. Given the angular separation of only $29''$ between \sn\ and the nucleus of NGC\,3310, we cannot exclude variable emission from the latter based on the LAT observations alone.

\vspace{0.1cm}
\textit{Nearby $\gamma$-ray sources.} --- The variable source 4FGL\,J1043.0+5316 lies well outside the 95\% localization region of the excess. Furthermore, its flux is consistent with that of a constant source during the first 120 days after discovery, increasing only during the last $\sim10$ days of our observations (Appendix~\ref{app:robust}). Both the spatial and temporal properties of the excess thus disfavor an association with this source.

\vspace{0.1cm}
\textit{Unrelated background source.} --- A flaring blazar behind NGC\,3310 could produce a transient excess coincident with the position of \sn, and we cannot exclude this possibility based on the LAT data alone. However, we do note that the timing of the blazar flare would have to be coincidental, since there are no other flaring episodes detected during our scan of the 17.9 years of \textit{Fermi}-LAT data. Furthermore, the nearest BZCAT source, 5BZQ J1044+5322 (also seen as CRATES J104410+532220) is located 0.811$^\circ$ from \sn, far outside the 95\% localization of the $\gamma$-ray emission~\citep{2015Ap&SS.357...75M}. The much deeper CRATES catalog does not identify any other source within 1$^\circ$ of \sn~\citep{2007ApJS..171...61H}. Finally, we note that it is quite possible that this BZCAT source is associated to the 4FGL\,J1043.0+5316, which lies less than 0.2$^\circ$ away. 

\subsection{Evidence for a Supernova Origin}
\label{sec:sn_origin}

At a distance of 19\,Mpc, the energy flux measured over the first 154 days after discovery, $(3.9\pm1.8)\times10^{-12}\efluxu$, corresponds to an isotropic-equivalent luminosity of $L_\gamma(1$--$500\GeV)=(1.7\pm0.8)\times10^{41}\ergs$. If associated with \sn, the excess could originate from particles accelerated at the shock formed through the interaction of the supernova ejecta with dense CSM. There are two potential mechanisms.

\vspace{0.1cm}

\textit{Hadronic emission.} --- Protons accelerated at the shock can efficiently produce $\gamma$-rays through inelastic $pp$ collisions in a sufficiently dense CSM. The corresponding energy-loss timescale is $t_{pp}\approx(\kappa\sigma_{pp}nc)^{-1}$, where $\kappa\approx0.5$ is the inelasticity, $\sigma_{pp}\approx30$\,mb is the cross section, and $n$ is the target nucleon density \citep{murase2019}. Motivated by the identification of a dusty AGB-like source coincident with \sn\ in pre-discovery JWST observations \citep{szalai2026}, we adopt a fiducial wind velocity of $v_w=10\kms$ \citep{hofner2018} and a mass-loss rate of $\dot M=0.01\msunyr$. Optical observations of SNe Ia-CSM suggest mass-loss rates of $\sim10^{-4}$--$10^{-1}\msunyr$ for $v_w\sim100\kms$ \citep[][and references therein]{griffith2025}, placing our fiducial $\dot M/v_w$ at the upper end of the inferred range. For a steady spherical wind, these parameters give an unshocked CSM density of $n=\dot M/(4\pi R^2v_wm_p)\approx3\times10^8\,\mathrm{cm^{-3}}$ at $R=10^{16}$\,cm, corresponding to $t_{pp}\approx86$\,days. Compression at the shock further reduces this timescale, allowing for efficient hadronic cooling over the timescales probed by our LAT observations \citep{murase2011,murase2019}.

For the adopted wind parameters and a shock velocity of $V_s=3000\kms$, the kinetic power processed by the shock is $L_\mathrm{sh}=\dot MV_s^3/(2v_w)\approx10^{43}\ergs$. Approximately one third of the proton energy lost through $pp$ collisions goes into $\pi^0$-decay $\gamma$-rays. The $\gamma$-ray luminosity in the LAT energy band is then
\begin{equation}
L_\gamma\approx\frac{1}{3}\epsilon_p f_{pp}f_\mathrm{LAT}L_\mathrm{sh},
\end{equation}
where $\epsilon_p$ is the proton acceleration efficiency, $f_{pp}$ is the fraction of proton energy lost through $pp$ collisions, and $f_\mathrm{LAT}$ is the fraction of the resulting $\gamma$-ray power in the 1--500\,GeV band. The measured luminosity thus requires
\begin{equation}
\epsilon_p\gtrsim0.05
\left(\frac{L_\mathrm{sh}}{10^{43}\ergs}\right)^{-1},
\end{equation}
with the lower limit obtained for $f_{pp}=f_\mathrm{LAT}=1$.

For $L_\mathrm{sh}\approx10^{43}\ergs$, this lower limit is comparable to the $\sim10\%$ acceleration efficiency assumed for supernovae \citep{Marti-Devesa:2024hic} and below the 10--20\% obtained in kinetic simulations of strong, quasi-parallel shocks \citep{Caprioli&Spitkovsky14}. For comparison, LAT non-detections of interacting core-collapse supernovae constrain $\epsilon_p$ to $\lesssim5$--10\% for SN\,2010jl \citep{murase2019} and, assuming a spherical CSM, to as little as 1\% for SN\,2023ixf \citep{Marti-Devesa:2024hic}.

\vspace{0.1cm}
\textit{Leptonic emission.} --- While most studies of $\gamma$-ray emission from interacting supernovae focus on hadronic processes, LAT data alone cannot distinguish $\pi^0$-decay emission from the inverse Compton scattering of the supernova photons by electrons accelerated at the shock. For an optical luminosity of $10^{43}\ergs$ and shock radii of $R\approx3\times10^{15}$ to $10^{16}$\,cm, the radiation energy density is $\approx0.3$--3\,erg\,cm$^{-3}$. Electrons with energies of several tens of GeV can produce $\gamma$-rays in the energy range of the observed excess. In the Thomson limit, inverse Compton losses dominate over synchrotron losses for magnetic fields of $\lesssim3$--9\,G, although Klein--Nishina effects become relevant at these energies.

Even if all of the energy transferred to nonthermal electrons were radiated in the LAT energy band, the measured luminosity would require an electron acceleration efficiency of $\epsilon_e\gtrsim0.02\,(L_\mathrm{sh}/10^{43}\ergs)^{-1}$. For our fiducial shock power, this is at the upper end of the efficiencies of $\sim1$--2\% obtained in kinetic simulations of strong, nonrelativistic shocks \citep{park2015,gupta2024}. Since only a fraction of the electron energy is expected to be radiated in the LAT energy band, a hadronic interpretation is energetically favored for the adopted shock parameters. A joint analysis of the radio and $\gamma$-ray emission of \sn\ could help distinguish between the two mechanisms. 

\vspace{0.1cm}
\textit{Timing.} --- The four photons above 5\,GeV arrived between days 27 and 114 after discovery, although we find no evidence for temporal variability within the first 154 days (Section~\ref{sec:scan}). For a shock velocity of $V_s\approx3000$--$10^4\kms$, the shock would have reached $R\approx(3$--$10)\times10^{15}$\,cm by day 114. Assuming a wind velocity of $v_w=10$--$20\kms$, the CSM at these radii would have been expelled approximately 50--300 years before the explosion. Interaction over such timescales after discovery is not unusual for SNe Ia-CSM. For instance, in PTF11kx the H$\alpha$ emission increased in strength for about a year \citep{silverman2013b}. The radio detection of \sn\ on day 150 \citep{baerway2026} provides independent evidence for prolonged CSM interaction. While free--free absorption by dense CSM can suppress early radio emission \citep{griffith2025}, the radio upper limits on day 10 are above the flux densities measured on day 150. The available radio and $\gamma$-ray observations therefore do not constrain the relative temporal evolution of the two emission components. 

\vspace{0.1cm}
\textit{Very-high-energy $\gamma$-rays and neutrinos.} --- The MAGIC observations of \sn\ on day 10 yielded no evidence for $\gamma$-ray emission above 800\,GeV \citep{paneque2026}. At such early times, very-high-energy $\gamma$-rays can be significantly attenuated through pair production on the optical photons of the supernova \citep{murase2019}. The MAGIC non-detection therefore does not necessarily disfavor a hadronic interpretation of the excess observed by the LAT. As the supernova expands and its photon density decreases, the optical depth to pair production is expected to decrease, motivating observations at later times. Hadronic interactions would also produce high-energy neutrinos. However, the IceCube search for neutrinos from \sn\ covered only days $-5$ to $+1$ \citep{icecube2026atel}, and thus does not probe the period of the observed $\gamma$-ray excess.

\section{Conclusions}
\label{sec:conclusions}

We have analyzed the first 154 days of \lat\ observations following the discovery of \sn, the closest known SN Ia-CSM. We find a hard $\gamma$-ray excess at the position of \sn\ with a local significance of $3.8\sigma$ above 1\,GeV. The excess is primarily driven by four photons with energies between 5.8 and 11.9\,GeV arriving between 27 and 114 days after discovery. Accounting for the trials associated with a scan over time windows and energy thresholds, we obtain an estimated post-trial significance of $3.7\sigma$.

We find no significant excess at the position of \sn\ in 17.9 years of pre-discovery LAT data, constraining any constant emission above 5\,GeV to less than $4\%$ of the post-discovery flux. While LAT data alone cannot establish an association with \sn, the spatial and temporal properties of the excess disfavor an origin in the nearby variable $\gamma$-ray source 4FGL\,J1043.0+5316 or in steady emission from the host galaxy, NGC\,3310.

If confirmed, this would be the first observation of GeV $\gamma$-ray emission from a thermonuclear supernova. The measured luminosity can be accounted for by the hadronic interactions of protons accelerated at the shock formed by the interaction of the supernova ejecta with dense CSM, assuming a shock power and proton acceleration efficiency comparable to those considered for interacting core-collapse supernovae. A leptonic origin remains possible but requires a relatively high electron acceleration efficiency for the adopted shock parameters.

Given the proximity of \sn\ and the evidence for prolonged CSM interaction, we encourage further observations with $\gamma$-ray observatories, particularly MAGIC, VERITAS, and CTAO-North, as we expect the opacity to very-high-energy $\gamma$-rays to decrease with time. A search for high-energy neutrinos over the period probed by the LAT could independently test the hadronic interpretation. Continued LAT observations, together with modeling of the optical, X-ray, and radio emission, could establish whether SNe Ia-CSM constitute a new class of nonthermal $\gamma$-ray sources.

\begin{acknowledgments}
MC acknowledges support from the European Union's Horizon Europe research and innovation programme under the Marie Sk\l{}odowska-Curie grant agreement No.~101282505 (nuDarkPaths).
TL acknowledges support from the Swedish Research Council under contract 2022-04283 and the Swedish National Space Agency under contract 117/19.
TL and AG acknowledge support from the EDUCATE Excellence Centre funded by the Swedish Research Council through grant Dnr 2022-06627.
AG has also received support from the Swedish Research Council through grant Dnr 2025-03692 and the Swedish National Space Agency, Dnr 2023-00226. 
The \textit{Fermi}-LAT data are publicly available from the \textit{Fermi} Science Support Center.

\textit{AI usage statement.}
Claude Code was used to assist with coding and data analysis workflows, and Claude was used for editing the text. AI tools were not used to generate scientific results or draw conclusions. All analysis, code, and the final text were produced, checked, and verified by the authors, who take full responsibility for the content of this work.
\end{acknowledgments}

\facilities{\textit{Fermi} (LAT)}
\software{fermipy \citep{wood2017}, Fermitools \citep{fermitools2019}, Astropy \citep{astropy:2022}, NumPy \citep{numpy:2020}, SciPy \citep{virtanen2020}, Matplotlib \citep{matplotlib:2007}}

\appendix
\restartappendixnumbering

\section{Spectral energy distribution and the host galaxy}
\label{app:sed}

\begin{figure}
\centering
\includegraphics[width=0.5\columnwidth]{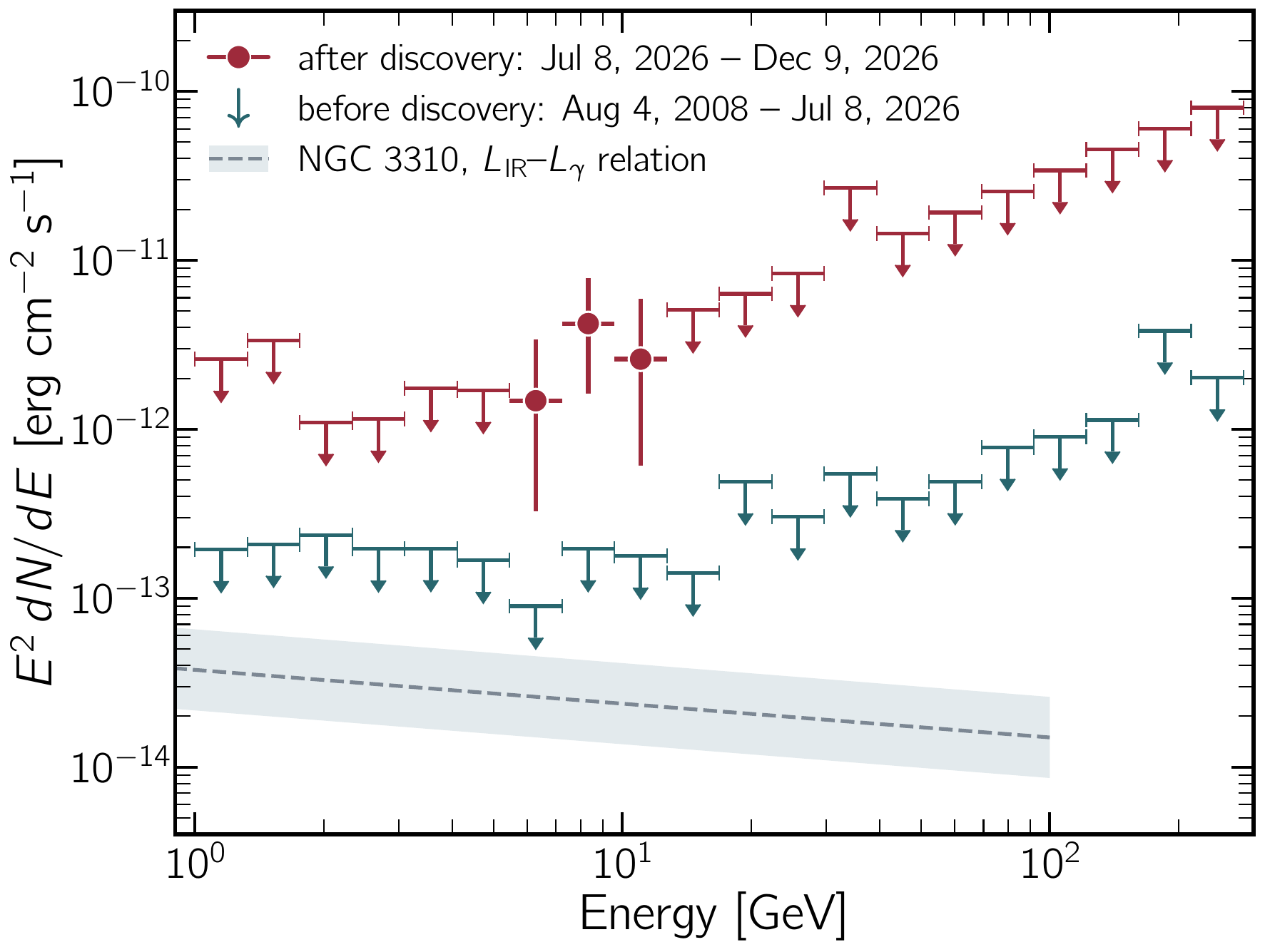}
\caption{SED at the position of \sn\ above 1\,GeV. \textcolor{sedburgundy}{Burgundy}: the 154 days after discovery (July 8 -- December 9, 2026), with points for bins with $\TS\geq4$ and 95\% upper limits otherwise. \textcolor{sedteal}{Teal}: 95\% upper limits from all data before the discovery (August 4, 2008 -- July 8, 2026). \textcolor{sedgray}{Gray}: the emission expected from NGC\,3310 from the $L_\mathrm{IR}$--$L_\gamma$ relation of star-forming galaxies \citep{ackermann2012}, for a photon index $\Gamma=2.2$ typical of these galaxies. The band shows the 0.24\,dex dispersion of the relation.}
\label{fig:sed}
\end{figure}

In Fig.~\ref{fig:sed}, we show the spectral energy distribution (SED) at the position of \sn\ for the first 154 days after discovery, along with the upper limits obtained from the pre-discovery LAT data (August 4, 2008 -- July 8, 2026) and the emission expected from its host galaxy, NGC\,3310. To estimate the $\gamma$-ray emission from NGC\,3310, we use the relation between the $\gamma$-ray (0.1--100\,GeV) and infrared (8--1000\,$\mu$m) luminosities of star-forming galaxies \citep{ackermann2012, Linden:2016fdd},

\begin{equation}
    \log\left(\frac{L_\gamma}{\mathrm{erg\,s^{-1}}}\right)
    = 1.17\log\left(\frac{L_\mathrm{IR}}{10^{10}\,L_\odot}\right)+39.28,
\end{equation}

\noindent with an intrinsic dispersion of 0.24\,dex. Given the infrared luminosity of NGC\,3310 ($L_\mathrm{IR}\approx4\times10^{10}\,L_\odot$), we expect a $\gamma$-ray luminosity of $\approx1.0\times10^{40}\ergs$, corresponding to an energy flux of $2.2\times10^{-13}\efluxu$ at 19\,Mpc. Assuming a photon index of $\Gamma=2.2$, typical of star-forming galaxies, we obtain an energy flux between 1 and 500\,GeV of $\approx1.3\times10^{-13}\efluxu$, a factor of $\sim30$ below the measured levels following the discovery of \sn\ (Section~\ref{sec:lat_apriori}). Since we cannot spatially resolve \sn\ and its host galaxy with the LAT, any emission from NGC\,3310 is included in our measurements. However, based on the above estimate, we expect the host galaxy to contribute only a few percent of the measured flux. Finally, the upper limits obtained from the pre-discovery LAT data are consistent with our prediction for NGC\,3310 (Figure~\ref{fig:sed}).

\section{Individual photons and light curve}
\label{app:photons}

In Table~\ref{tab:photons}, we list the four \texttt{SOURCE}-class photons with energies above 5\,GeV within $0.25^\circ$ of \sn\ after $t_0$. The two photons closest to \sn\ belong to PSF3 and PSF2, the two event types with the best angular resolution. The 9.3\,GeV photon also belongs to PSF3, although its angular offset of $0.219^\circ$ corresponds to the 98th percentile of the PSF at this energy. The 9.6\,GeV photon belongs to PSF0, for which the 68\% containment radius at this energy is $0.50^\circ$, and thus provides little information on the localization of the excess. Under our best-fit model, we obtain probabilities of association with the source at the position of \sn\ of 0.87 for the 9.3\,GeV photon and 0.96--1.00 for the remaining three photons.

\begin{deluxetable}{lcccc}
\tablecaption{\texttt{SOURCE}-class events with $E>5\GeV$ within $0.25^\circ$ of \sn\ after $t_0$ (zenith angle $<100^\circ$), marked in Figure~\ref{fig:tsmap}d. \label{tab:photons}}
\tablehead{
\colhead{Arrival (UTC)} & \colhead{Day} & \colhead{$E$ (GeV)} & \colhead{Offset ($^\circ$)} & \colhead{Type}
}
\startdata
2026-08-04 08:37 & 27.1 & 5.8 & 0.040 & front, PSF3 \\
2026-09-06 07:13 & 60.1 & 9.3 & 0.219 & front, PSF3 \\
2026-10-17 09:56 & 101.2 & 11.9 & 0.059 & back, PSF2 \\
2026-10-30 07:45 & 114.1 & 9.6 & 0.137 & back, PSF0 \\
\enddata
\tablecomments{Type gives the conversion type and the PSF event type, from PSF0 (widest PSF) to PSF3 (narrowest).}
\end{deluxetable}

\subsection{Light curve} 
\label{sec:lc}

\begin{figure}
\centering
\includegraphics[width=0.5\columnwidth]{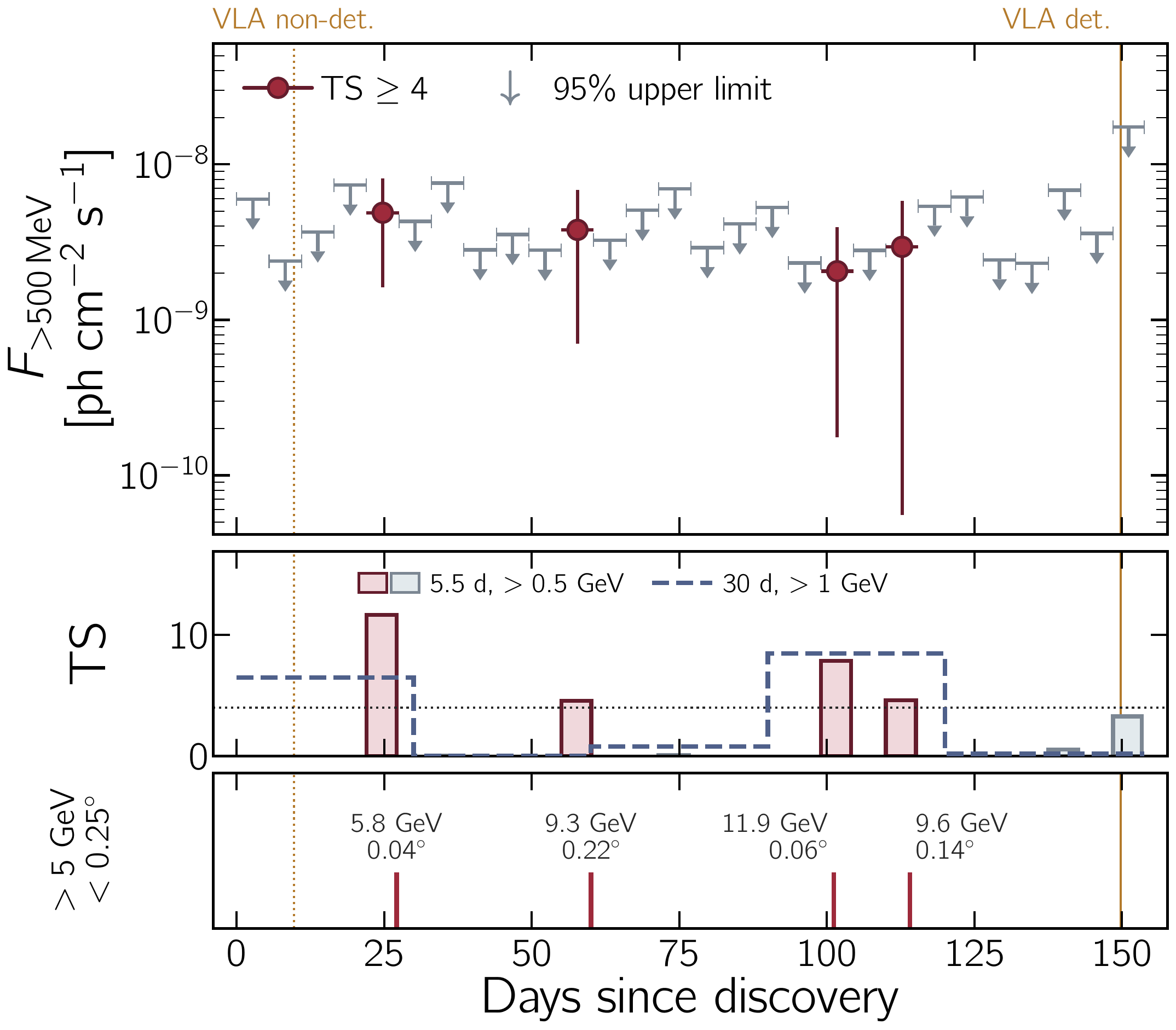}
\caption{\lat\ light curve of \sn\ ($E>500\MeV$, 5.5-day bins starting at $t_0$). \textit{Top:} photon flux for bins with $\TS\geq4$ (circles) and 95\% upper limits otherwise. \textit{Middle:} TS per 5.5-day bin (bars; pink for $\TS\geq4$), and TS of the light curve above 1\,GeV in 30-day bins starting at $t_0$ (dashed line; the last bin covers days 120--154). The dotted line marks $\TS=4$. \textit{Bottom:} arrival times of \texttt{SOURCE}-class events with $E>5\GeV$ within $0.25^\circ$ of \sn, labeled with energy and angular offset. Time is in days since discovery ($t_0$). The dotted and solid vertical lines mark the VLA non-detection (day 10) and detection (day 150). The last 5.5-day bin covers 5.25 days and contains a single 31.1\,GeV photon $0.48^\circ$ from \sn, whose association with \sn\ is uncertain.}
\label{fig:lc}
\end{figure}

In Fig.~\ref{fig:lc}, we show the LAT light curve at the position of \sn\ above 500\,MeV in 5.5-day bins starting at $t_0$. In each time bin, we allow the normalizations of \sn, nearby sources, and the diffuse components to vary, while fixing the photon index of \sn\ to $\Gamma=2$. We find four time bins with $\TS\geq4$ ($\TS=11.7$, 4.6, 7.9, and 4.6), each containing one of the four photons listed in Table~\ref{tab:photons}. The highest TS corresponds to a local significance of $3.4\sigma$ ($2.4\sigma$ after accounting for the 28 time bins). In the last time bin (December 3--9), which encompasses the VLA detection of \sn, we obtain $\TS=3.3$ and a 95\% upper limit on the photon flux of $1.7\times10^{-8}\fluxu$. Most of the TS in this bin comes from a single 31.1\,GeV photon, which we discuss below. 

We additionally construct a light curve above 1\,GeV in 30-day bins starting at $t_0$, with the last bin extending to the end of our data (Figure~\ref{fig:lc}, middle). Most of the excess is concentrated in the first ($\TS=6.5$) and fourth ($\TS=8.5$) time bins, corresponding to days 0--30 and 90--120, respectively, with $\TS<1$ in the other three bins.

\textit{The last light-curve bin.} --- The last bin contains a single back-converting photon of 31.1\,GeV. The photon arrived on 2026 December 8 (day 153.5), three days after the VLA detection, $0.48^\circ$ from \sn\ and $0.47^\circ$ from the catalog position of 4FGL\,J1043.0+5316 ($0.65^\circ$ from its refit position). It is the only photon above 20\,GeV within $0.5^\circ$ of \sn\ in our data. It belongs to PSF1, for which the 68\% and 95\% containment radii at 31\,GeV are $0.12^\circ$ and $0.32^\circ$. At this energy, only 1.5\% of PSF1 photons from a point source arrive more than $0.47^\circ$ from it, which disfavors, but does not exclude, an origin in either \sn\ or the neighbor. Our likelihood fits use the PSF averaged over all event types, for which this fraction is 5\%, and therefore assign part of the photon to \sn. 4FGL\,J1043.0+5316 has a soft spectrum ($\Gamma=2.7$), although it brightened in the same days (Appendix~\ref{app:robust}). The diffuse background predicts 0.08 photons above 20\,GeV within $0.5^\circ$ of \sn\ over the 154 days, so the photon may also be background, or come from an unrelated source. Ending the data at day 150 lowers the full-window $\TSu$ by only 0.3 above 1\,GeV and 1.3 above 5\,GeV, so our results do not depend on this photon.

\section{Robustness checks and nearby sources}
\label{app:robust}

\textit{Event selection.} --- Our results are relatively insensitive to the choice of event selection and zenith-angle cut. Using \texttt{CLEAN}-class events (\texttt{P8R3\_CLEAN\_V3}, with the corresponding isotropic template), we obtain $\TS=14.8$ and 21.0 above 1 and 5\,GeV, respectively, compared to $\TS=14.4$ and 20.1 for \texttt{SOURCE}-class events. Adopting zenith-angle cuts of $90^\circ$ and $105^\circ$, we obtain $\TS=13.7$ and 13.9 above 1\,GeV, respectively. In all cases, the flux of the source at the position of \sn\ changes by less than 10\%.

\textit{PSF event types.} --- Our \texttt{fermipy} analysis uses the PSF averaged over front- and back-converting events, and our unbinned likelihood analysis (Section~\ref{sec:scan}) uses separate PSFs for front- and back-converting events. Repeating both analyses with the four PSF event types as separate components, each with its own isotropic template, changes the TS by less than 1 in all four fits listed in Table~\ref{tab:fits} ($\TS=14.6$, 14.9, 20.1, and 22.0) and leaves the fluxes unchanged.

\textit{4FGL\,J1043.0+5316.} --- Of particular interest to our analysis is the nearby source 4FGL\,J1043.0+5316, unassociated in 4FGL-DR4 (but see Section~\ref{sec:origin}), which is highly variable (variability index of 195 in 4FGL-DR4). In the 154 days preceding the end of our pre-discovery data set and the first 154 days after $t_0$, we obtain photon fluxes above 1\,GeV of $(1.4\pm0.3)\times10^{-9}\fluxu$ and $(0.9\pm0.3)\times10^{-9}\fluxu$, respectively, both higher than the flux reported in 4FGL-DR4 ($1.8\times10^{-10}\fluxu$). Despite the higher flux of 4FGL\,J1043.0+5316 in the former interval, we find no excess at the position of \sn\ ($\TS=0$). Furthermore, in 30-day bins after $t_0$, the flux of 4FGL\,J1043.0+5316 is consistent with that of a constant source over the first 120 days. Its flux increases by a factor of 5--7 only in the last $\sim10$ days of our observations, after the arrival of all four photons listed in Table~\ref{tab:photons}. The angular separations between these photons and the catalog position of 4FGL\,J1043.0+5316 range from $0.63^\circ$ to $0.80^\circ$, corresponding to three to four times the respective 95\% PSF containment radii for the three PSF2 and PSF3 events.

\subsection{Pre-discovery photon counts}
\label{app:counts}

In Table~\ref{tab:archive}, we report the photon counts before and after the discovery of \sn\ for different energy thresholds and angular separations. Lowering the energy threshold from 5 to 1\,GeV, we find a mild excess in the pre-discovery photon counts ($16.3\pm7.0$ photons within $0.25^\circ$ of \sn), although this amounts to only $\approx8\%$ of the excess expected under the constant-source hypothesis. Given the considerably broader PSF of the LAT at these energies and the significance of the nearby source 4FGL\,J1043.0+5316 ($\TS=135$ above 1\,GeV in the pre-discovery data), some contribution from this source to the photon counts around \sn\ is expected. Indeed, accounting for this source in our likelihood analysis, we obtain only $\TS=1.7$ at the position of \sn.

\begin{deluxetable}{lcc}
\tablecaption{Photon counts in the vicinity of \sn\ before and after its discovery. \label{tab:archive}}
\tablehead{
\colhead{Selection} & \colhead{Post-discovery} & \colhead{Pre-discovery}
}
\startdata
$E>5\GeV$, $r<0.15^\circ$ & 3 / 0.02 & $0.7\pm1.5$ (119) \\
$E>5\GeV$, $r<0.25^\circ$ & 4 / 0.07 & $1.7\pm2.5$ (157) \\
$E>1\GeV$, $r<0.25^\circ$ & 7 / 1.64 & $16.3\pm7.0$ (214) \\
$E>1\GeV$, $r<0.5^\circ$ & 13 / 6.57 & $40.4\pm14.1$ (256) \\
\enddata
\tablecomments{For the post-discovery observations (154 days), we report the observed and expected background photon counts. For the pre-discovery observations (August 4, 2008 -- July 8, 2026), we report the background-subtracted photon counts, with the expected excess for a constant source emitting at the post-discovery rate given in parentheses. We estimate the background contribution from the photon counts within a $1$--$2^\circ$ annulus around \sn, masking the 4FGL sources.}
\end{deluxetable}

\section{Calibration of the time-window and energy scan}
\label{app:trials}

\subsection{Unbinned likelihood and empirical null distribution}

To estimate the probability of finding an excess comparable to that observed at the position of \sn\ in the absence of a supernova signal, we repeat our search at 54 blank-sky positions located between $3^\circ$ and $13^\circ$ from \sn\ (Figure~\ref{fig:trials}a). We select these positions from a grid with a spacing of approximately $1^\circ$, requiring a separation of at least $1.8^\circ$ from any 4FGL source and $1.2^\circ$ between the selected positions. The former requirement excludes approximately 80\% of the area within the annulus, resulting in a nonuniform spatial distribution of our blank-sky positions. In particular, 20 of the 54 positions lie in the largest region free of cataloged sources, south of \sn. We find no indication that this region preferentially produces large $\TSu$ values: of the realizations with $\TSu>12$, 17 originate from positions within this region and 26 from positions outside it. The distributions of the maximum $\TSu$ obtained from the original data at the two sets of positions are also consistent. To increase the statistics of our null sample, we generate an additional 30 realizations at each position by redrawing the photon arrival times according to the exposure while preserving their energies and directions. Our null sample thus consists of 54 original blank-sky observations and 1620 time-scrambled realizations.

For each of the 1674 null realizations, we repeat the scan over 1984 hypotheses (496 time windows and four minimum energy thresholds) described in Section~\ref{sec:scan}, adopting the same event selection, region radius ($1.5^\circ$), and unbinned likelihood analysis as for \sn. We record the maximum $\TSu$ obtained in each scan.

The inclusion of the time-scrambled realizations allows us to sample chance clustering of photons from faint persistent sources. In the original data at the 54 blank-sky positions, we obtain a maximum $\TSu$ of 12.7 and a median of 4.9. The time-scrambled realizations extend the tail to higher values. In particular, the realization with the largest $\TSu$ (25.0) is obtained at a position with $\TSu=12.3$ in the original LAT data. In this realization, approximately ten photons cluster by chance within the first 10 days. Since the photon energies and directions are preserved in the time scrambling, concentrating these photons into a shorter time window reduces the expected background contribution, substantially increasing the TS.

\subsection{Tail extrapolation and bootstrap uncertainties}

None of the 1674 realizations reaches the observed $\TSu=25.6$ (Figure~\ref{fig:stats}b). The nominal counting resolution of our null sample is $1/1675\approx6\times10^{-4}$. To estimate the $p$-value corresponding to the observed $\TSu$, we fit an exponential function to the tail of the distribution. Fitting the distribution above $\TSu=12$, we obtain $p\approx1.2\times10^{-4}$ ($3.7\sigma$). Varying the minimum $\TSu$ included in the fit between 8 and 15, we obtain $p=(1.1$--$2.9)\times10^{-4}$, corresponding to significances of 3.4--3.7$\sigma$.

\begin{figure*}
\centering
\includegraphics[width=\textwidth]{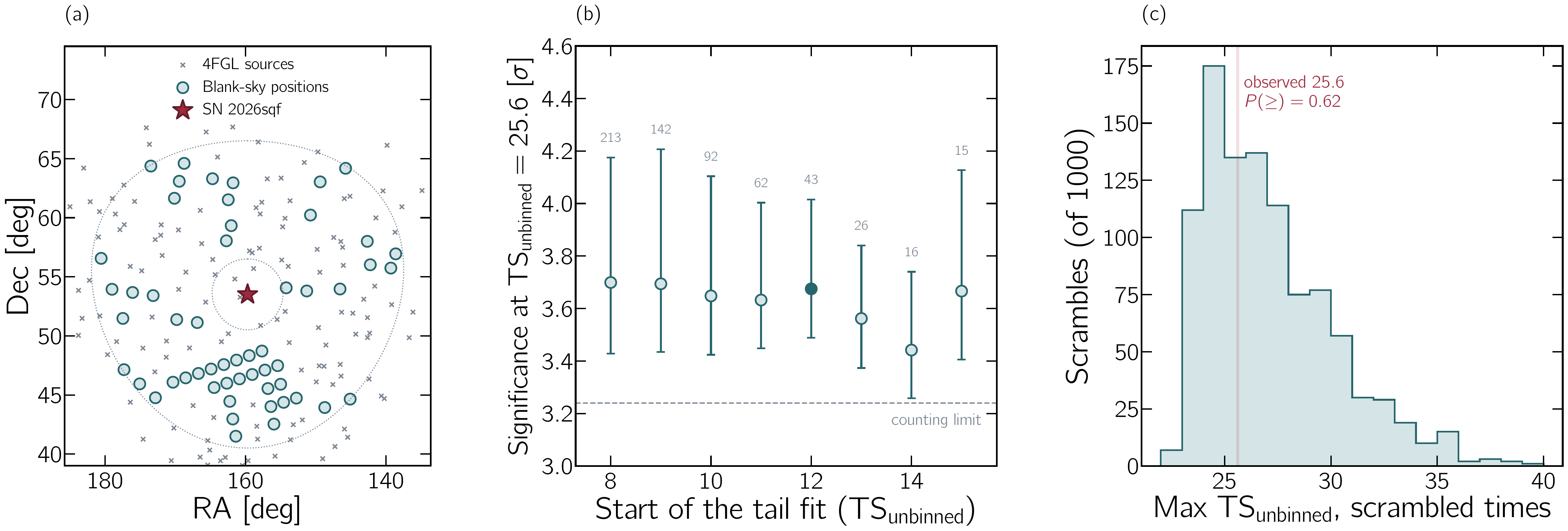}
\caption{Details of the statistical calibration.
(a) The 54 blank-sky positions (circles) in equatorial coordinates, $3$--$13^\circ$ from \sn\ (star), each more than $1.8^\circ$ from any 4FGL source (crosses).
(b) Estimated post-trial significance as a function of the lower $\TSu$ threshold adopted for the exponential fit to the tail of the null distribution. The filled circle marks our adopted threshold of $\TSu=12$. Error bars indicate the 16th--84th percentiles obtained by bootstrapping the 54 blank-sky positions, and the numbers above the error bars indicate the number of realizations in the fitted tail. The dashed horizontal line marks the nominal counting limit of the null sample.
(c) Distribution of maximum $\TSu$ values obtained from 1000 time-scrambled realizations of the post-discovery data at the position of \sn. The faint vertical line marks the observed value of $\TSu=25.6$, which is reached or exceeded in 62\% of the realizations.}
\label{fig:trials}
\end{figure*}

The time-scrambled realizations at a given blank-sky position differ only in the arrival times of the photons and are therefore correlated. In fact, 18 of the 43 realizations with $\TSu>12$ originate from a single blank-sky position. To assess how sensitive our estimate of the post-trial significance is to the choice of blank-sky positions, we bootstrap the 54 positions rather than the individual realizations. In each bootstrap sample, we draw 54 positions with replacement, retain all 31 realizations associated with each selected position, and repeat the exponential fit to the tail of the resulting distribution. In this way, we preserve the correlations between realizations at the same position. For a fit above $\TSu=12$, we obtain a median significance of $3.7\sigma$, with the 16th and 84th percentiles corresponding to 3.5 and 4.0$\sigma$, respectively. Figure~\ref{fig:trials}b shows how the inferred significance and its uncertainty vary with the minimum $\TSu$ we include in the fit.

\subsection{On-source pre-discovery trials}

The pre-discovery data also allow us to estimate the probability of finding a comparable excess at the position of \sn\ itself. We divide the pre-discovery data into 42 non-overlapping intervals of 154 days (i.e., the duration of our post-discovery observations) and repeat the scan described in Section~\ref{sec:scan}, treating the beginning of each interval as $t_0$. Unlike the blank-sky trials, this approach incorporates any contribution from the host galaxy, nearby 4FGL sources, and the local diffuse background into the null distribution.

As shown in Figure~\ref{fig:stats}a, none of the 42 intervals yields an excess comparable to that obtained in our post-discovery analysis ($\TSu=25.6$). The largest $\TSu$ obtained in these intervals is 12.7, with a median of 5.2 and a 90th percentile of 8.8. Given the limited number of pre-discovery intervals, we cannot directly estimate the probability of finding an excess comparable to that observed after discovery. Following the same approach as for the blank-sky trials, we therefore fit an exponential function to the tail of the distribution of maximum $\TSu$ values. Varying the lower $\TSu$ threshold for the exponential fit between 4 and 7, we obtain $p=(1.7$--$5.3)\times10^{-4}$, corresponding to an estimated post-trial significance of 3.3--3.6$\sigma$.

To test the sensitivity of our results to the choice of interval boundaries, we repeat the analysis, shifting the boundaries in increments of one tenth of the duration of each interval. The largest $\TSu$ among the resulting 416 overlapping intervals is 15.8. Since these intervals are not independent, we use them only to assess the robustness of our results.

In Figure~\ref{fig:stats}b, we compare the distributions of maximum $\TSu$ values obtained from the pre-discovery data at the position of \sn\ and from the blank-sky trials. We find no statistically significant difference between the distributions over the range probed by the pre-discovery sample, suggesting that the background fluctuations at the position of \sn\ are similar to those at blank-sky positions. Fitting the tail of the distribution obtained from the original data at the 54 blank-sky positions yields an estimated significance of 3.7--4.1$\sigma$.

\subsection{Temporal variability after discovery}

To investigate whether the arrival times of the photons at the position of \sn\ are consistent with those expected from a constant source, we generate 1000 realizations by redrawing their arrival times according to the exposure. In 62\% of these realizations, the maximum $\TSu$ is equal to or larger than that obtained in the original data (Figure~\ref{fig:trials}c). We thus find no evidence for temporal variability within the first 154 days after discovery based on this test.

\bibliography{refs}{}
\bibliographystyle{aasjournal}

\end{document}